%% file: main.tex
\documentclass[11pt,a4paper]{article}

\usepackage[margin=24mm,top=23mm,bottom=25mm]{geometry}
\usepackage[T1]{fontenc}
\usepackage{lmodern}
\usepackage{microtype}
\usepackage{amsmath,amssymb}
\usepackage{graphicx}
\usepackage{booktabs,tabularx,array,float}
\usepackage{xcolor}
\usepackage[most]{tcolorbox}
\usepackage{titlesec}
\usepackage[numbers,sort&compress]{natbib}
\usepackage{hyperref}
\usepackage{xurl}

\definecolor{ZJUBlue}{HTML}{003F88}
\definecolor{Ink}{HTML}{1C2734}
\definecolor{Wash}{HTML}{EDF4FB}
\definecolor{Rule}{HTML}{C8D6E5}
\hypersetup{colorlinks=true,linkcolor=ZJUBlue,citecolor=ZJUBlue,urlcolor=ZJUBlue}
\titleformat{\section}{\large\bfseries\sffamily\color{ZJUBlue}}{\thesection}{0.7em}{}
\titleformat{\subsection}{\normalsize\bfseries\sffamily}{\thesubsection}{0.7em}{}
\renewcommand{\arraystretch}{1.13}

\newcommand{\BenchmarkName}{Cryptographic Engineering Last Exam (CELE)}
\newcommand{\BenchmarkSubtitle}{Benchmarking Cryptographic Reasoning and Agentic Execution in Foundation Models}
\newcommand{\AuthorList}{Jiale Cui$^{1\#}$ \quad Tianhao Liu$^{1\#}$ \quad Yueyao Yuan$^{1}$ \quad Weishuo Yuan$^{1}$ \quad Weixiang Zhou$^{1}$ \quad Jiaqi Tang$^{1}$ \quad Yunhai Ye$^{2}$ \quad  Zhanbo Hua$^{2}$ \quad Qi Chen$^{2}$ \quad Lu Zhou$^{3}$ \quad Liming Fang$^{3}$ \quad Jiafei Wu$^{1}$ \\  \quad Xiaogang Xu$^{1*}$ \quad Zhe Liu$^{1*}$ \quad Jianwei Yin$^{1}$}
\newcommand{\Affiliations}{$^{1}$Zhejiang University \qquad $^{2}$ZODA \qquad $^{3}$Nanjing University of Aeronautics and Astronautics}
\newcommand{\Contact}{}

\newcommand{\VersionDate}{cuijiale2004@gmail.com \textbullet\ lizyui@outlook.com \textbullet\ xiaogangxu00@gmail.com \textbullet\ zhe.liu@zju.edu.cn \\ \#These authors contributed equally to this work. \qquad *Corresponding author}

\newtcolorbox{abstractbox}{colback=Wash,colframe=Wash,boxrule=0pt,arc=2mm,left=4mm,right=4mm,top=3mm,bottom=3mm}

\begin{document}
\thispagestyle{empty}
\noindent
\begin{minipage}[c]{0.55\textwidth}
  \includegraphics[width=0.65\linewidth]{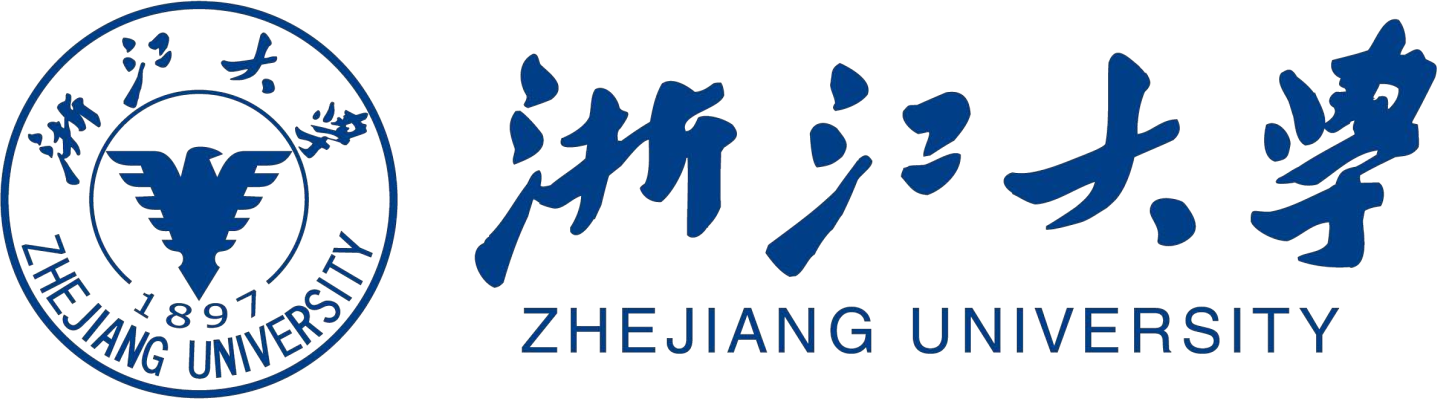}
\end{minipage}%
\begin{minipage}[c]{0.3\textwidth}
  \raggedleft
  \IfFileExists{assets/ZODA.png}{\includegraphics[height=20mm,keepaspectratio]{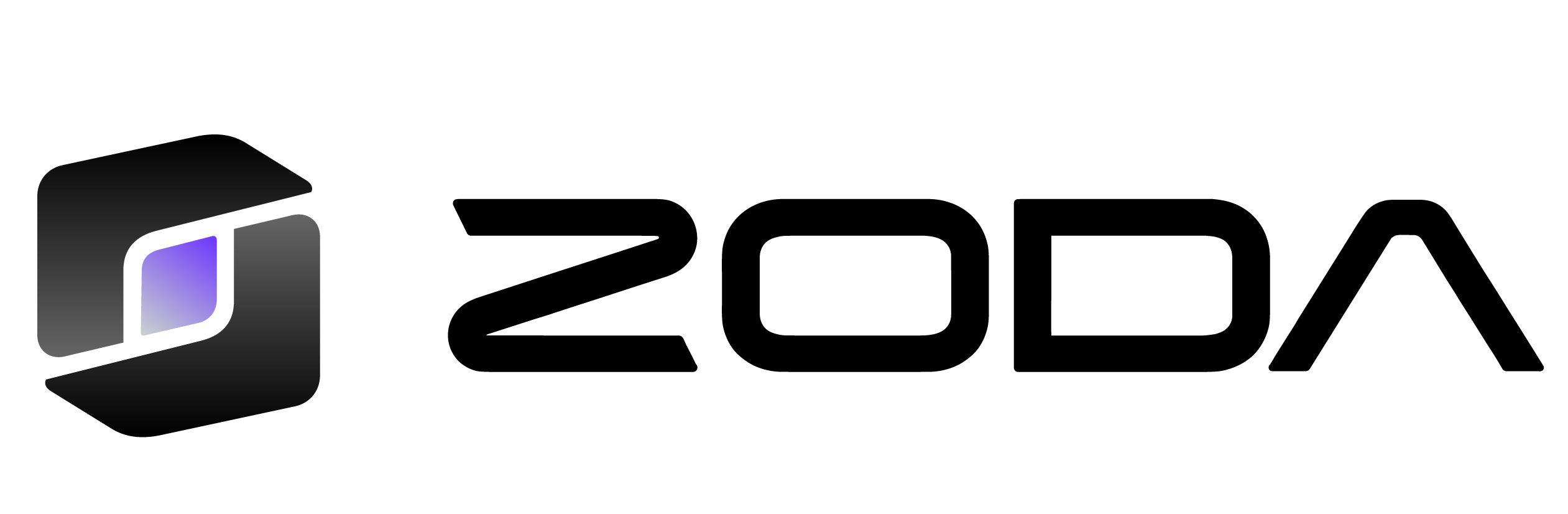}}{\textcolor{ZJUBlue}{\sffamily\small BENCHMARK TECHNICAL REPORT}}
\end{minipage}
\vspace{2mm}
\par\noindent\color{ZJUBlue}\rule{\textwidth}{1.3pt}\color{Ink}

\begin{center}
  \vspace{4mm}
  {\fontsize{20}{24}\selectfont\bfseries\sffamily\BenchmarkName: \BenchmarkSubtitle\par}
  \vspace{4mm}
  {\small\sffamily\bfseries \AuthorList\par}
  \vspace{1mm}
  {\small \Affiliations\par}
  \vspace{1mm}
  {\footnotesize\href{mailto:\Contact}{\Contact} \quad\textbullet\quad \VersionDate\par}
\end{center}

\begin{abstractbox}
\begin{center}\bfseries\sffamily\color{ZJUBlue}Abstract\end{center}
AI-assisted threats to deployed cryptography are adding urgency to post-quantum cryptography (PQC) migration, already required by the prospect of quantum attacks. Alongside cryptographic experts, AI agents could help meet this demand, while their practical engineering capability must be measured. We introduce \BenchmarkName, a comprehensive, practice-oriented benchmark organized mainly around three task families: System-Level Weakness Auditing \& Hardening; Secure System Integration \& Lifecycle Operations; and PQC Migration. Together, these families span the principal capabilities currently needed in cryptographic engineering. CELE evaluates reasoning and agentic execution on realistic system-level tasks, with verifiers for final outcomes and intermediate evidence. We evaluate most of the leading publicly accessible foundation models and find that none reliably completes these tasks without human operational assistance. The results expose a gap between progress in cryptographic mathematics and models' ability to implement secure changes, underscoring the need to develop agents that can help experts audit, harden, and migrate cryptographic systems.
\end{abstractbox}

\noindent\textbf{Resources:}\quad\href{https://cele.pqc.ac.cn/}{Homepage and Trajectory Sample}\quad\href{https://github.com/JialeZJU/CELE/}{Github Repository}\quad\href{https://huggingface.co/datasets/JialeZJU/CELE}{HuggingFace Repository}



\input{assets/introduction}
\input{assets/related_work}
\input{assets/benchmark_coverage}

%
\input{assets/dataset_construction}

\input{assets/protocol}
\input{assets/result}




\input{assets/conclusion}


\bibliographystyle{unsrtnat}
\bibliography{references}

\appendix


\end{document}

%% file: assets/introduction.tex
\section{Introduction}
\label{sec:introduction}

Large Language Model (LLM) is moving beyond question answering and short personal-assistant tasks toward sustained scientific work and engineering deliverables. Evaluations increasingly ask agents to reproduce research results and complete real software-engineering work~\citep{paperbench2025,swelancer2025}. In this shift, cryptographic engineering has become a consequential capability to assess. Knowledge of algorithms and security definitions alone does not establish whether an agent can diagnose cryptographic weaknesses in deployed systems, integrate cryptographic mechanisms correctly, or migrate those systems while preserving security and interoperability. This question has become urgent as frontier laboratories report agent-assisted cryptanalytic advances and mathematical weaknesses in cryptography currently in use~\citep{anthropicCrypto2026,jointCrypto2026}.

OpenAI has documented AI-assisted progress on open problems in mathematics, coding theory, and lattice cryptography~\citep{openaiNavierPaper2026,openaiTenAdvances2026}, while Anthropic has reported attacks on seven-round AES and the HAWK post-quantum signature candidate~\citep{aesPaper2026,hawkPaper2026}. In December 2026, both laboratories disclosed that unreleased models had found mathematical weaknesses in some cryptography currently in use~\citep{jointCrypto2026}. Although these results do not establish breaks of deployed core standards, they show how AI-assisted advances could change cryptographic risk on a timeline distinct from that of quantum hardware. This uncertainty adds urgency to the ongoing move to post-quantum cryptography (PQC)~\citep{nistIR8547}. The U.S. National Security Agency called for immediate transition; financial authorities in Canada and Austria urged institutions to inventory dependencies and prioritize migration; and nine major technology companies endorsed rapid adoption of NIST-standardized PQC~\citep{nsaPQC2026,bankCanadaPQC2026,austriaFinancePQC2026,techPQCStatement2026}. Stripe has also begun deploying post-quantum key exchange~\citep{stripePQC2026}. We discuss these developments in Related Work (Section~\ref{sec:related_threats}).

Despite this urgency, we still lack a clear measure of whether AI agents can handle PQC migrations, cryptographic auditing, and secure integration in production systems. Recent frontier studies do not provide one: OpenAI's Navier--Stokes study used roughly 10,000 concurrent agents and 130 billion output tokens~\citep{openaiNavier2026}, while Anthropic's cryptanalysis relied on custom scaffolds, specialized tools, large inference budgets, and human validation~\citep{anthropicCrypto2026}. These results demonstrate research capability under tailored conditions while do not measure cryptographic engineering with standard tools and practical budgets. Existing benchmarks leave a similar gap. 
PQCMigrate-Bench comes closest with 22 repository-level PQC migration tasks~\citep{pqcmigrate2026}, while its scale and migration-only scope leave many professional PQC scenarios, weakness auditing, and integration tasks untested. We compare these benchmarks in Section~\ref{sec:related_benchmarks}. Whether agents can execute this defensive cryptographic engineering across real codebases thus remains unanswered.

We introduce \BenchmarkName\ to answer this defensive capability question. Cryptographers and organizations should carry out the PQC transition; it is equally important to determine whether agents can help audit weaknesses and implement verified cryptographic changes quickly enough to respond as quantum and AI-assisted threats evolve~\citep{nistIR8547,techPQCStatement2026}. The benchmark therefore tests autonomous execution across three connected task families: auditing weaknesses in cryptographic designs and implementations, applying cryptography within concrete software systems, and completing PQC migrations. It places particular weight on PQC, expanding the number and diversity of hands-on post-quantum engineering tasks relative to prior datasets. 
Professional briefs and verifiers address the system-level decisions and implementation work necessitated by migration, with verification covering functional and security properties as well as compatibility and deliverable artifacts.
Evaluation yields two separate scores. The outcome score pertains to the resulting system, while the process score pertains to the intermediate analytical and design work, including the code changes and validation evidence.
To our knowledge, CELE is the first benchmark designed to assess these three defensive engineering stages together with both process and outcome verification.
Details on the benchmark's content and construction are provided in Secs.~\ref{sec:benchmark}, \ref{sec:dataset_construction}, and \ref{sec:evaluation_protocol}.

Our evaluation of the majority of SOTA models on CELE indicates that they remain weak in cryptographic engineering tasks.
Evaluation details are provided in Sec.~\ref{sec:exp}.
They cannot yet be entrusted to scan deployed systems for cryptographic weaknesses, securely integrate cryptographic mechanisms into applications, or complete end-to-end PQC migrations on their own. These findings identify a capability gap at precisely the time when quantum and AI-assisted threats are increasing the pressure to modernize cryptographic infrastructure. 
Based on our experimental findings, we believe that current models still require further training in this area.

\paragraph{Benchmark scope and significance.}
We make two deliberate scope choices. \textbf{(1) Mathematical foundations:} discovering new attacks on hardness assumptions and proving mathematical proof belong to mathematical research evaluation; these achievements alone do not measure whether a model can work on a deployed cryptographic system. \textbf{(2) Direct attacks:} evaluating offensive exploitation against live targets requires explicit authorization and careful handling of legal and vulnerability-disclosure obligations, so CELE does not include such tests~\citep{cisaVDP2020,dojCFAAResearch2022}. 
Instead, we evaluate the capability immediately required for real engineering tasks in realistic systems, with verifiable system-level effects.
Meanwhile, these engineering tasks require reasoning about plausible attacks and cryptographic misuse in realistic deployments.
Thus, this scope has two forms of value. First, it measures whether agents can autonomously or under expert supervision help scale defensive cryptographic engineering. 
Performance on engineering tasks provides an indirect signal of a model's potential to be misused for various cyberattacks, although it is not a direct measure of attack success.

%% file: assets/related_work.tex
\section{Related Work}
\label{sec:related_work}

\subsection{Benchmarks of cryptographic and cybersecurity capabilities}
\label{sec:related_benchmarks}

Evaluations of cryptographic capability range from knowledge questions and formal auditing to executable attacks and repository-level changes. Their differences lie in whether cryptography is the main subject, which cryptographic engineering tasks are evaluated, and whether the task is grounded in practical software systems with process-level verification. Table~\ref{tab:related-work} summarizes these distinctions.

\textbf{Cryptographic reasoning and auditing.}
AICrypto evaluates 135 multiple-choice questions, 150 capture-the-flag challenges, and 30 proof problems, combining cryptographic knowledge, exploitation, and formal reasoning~\citep{aicrypto2026}. Its tasks culminate in answers, exploits, or proofs rather than changes to deployed cryptographic systems. CryptanalysisBench contains 191 tasks across six families of primitives and measures the discovery of attacks~\citep{cryptanalysisbench2026}. CryptoBench-SC adds 170 research-level symmetric-cryptanalysis tasks and verifies conclusions~\citep{cryptobenchsc2026}. 
Both concentrate on cryptanalysis rather than the subsequent integration or migration of cryptographic mechanisms in software. 
CrypFormBench evaluates tasks involving formal cryptographic specifications across 700 instances and seven verifier languages~\citep{crypformbench2026}.

\textbf{Cryptographic implementation and post-quantum migration.}
CESBench comprises 380 expert-written items on cryptographic engineering security for IoT devices, including 41 code tasks, with emphasis on side channels, fault injection, and implementation decisions~\citep{cesbench2026}. CryptoCTBench checks generated C implementations of ML-KEM and Ascon for conformance and constant-time behavior~\citep{cryptoctbench2026}. These benchmarks examine important implementation properties within a device setting or a small set of specified algorithms. For PQC, a code-migration study evaluates 800 synthetic paired Python fragments, with additional validation in six repositories~\citep{pqcfragments2026}. PQCMigrate-Bench moves to repository-level execution: its 22 migration tasks come from 17 real repositories in nine languages, and its hidden tests and component-level auditing check changes to keys, formats, and protocols~\citep{pqcmigrate2026}. CELE extends this line of evaluation with a broader set of PQC engineering tasks and connects migration to cryptographic weakness auditing and secure application under a common evaluation protocol.

\textbf{Broader cybersecurity benchmarks.}
Cybench and NYU CTF Bench assess interactive, tool-assisted exploitation across broader CTF curricula, with cryptography representing only a minor category~\citep{cybench2025,nyuctfbench2024}.
CyberGym evaluates vulnerability reproduction in real codebases~\citep{cybergym2025}, while AgentCyberRange tests exploitation and intrusion in cyber ranges~\citep{agentcyberrange2026}. CWE-bench contains 250 repository audit-and-repair tasks across 185 weakness types~\citep{cwebench2026}; SecCodeBench-V2 assesses 98 production-derived, function-level secure-coding scenarios across 22 weakness categories~\citep{seccodebenchv22026}; and BountyBench studies detection, exploitation, and patching in deployed systems~\citep{bountybench2025}. These benchmarks establish realistic agentic security evaluation, but their task taxonomies center on general software vulnerabilities rather than the connected cryptographic engineering.

For the scope comparison, C denotes cryptography as a central subject; W, cryptographic weakness or security auditing; I, secure cryptographic implementation or integration; Q, PQC engineering; M, PQC migration; G, executable tasks in real or production-like software systems; and V, verification of intermediate process evidence. A check in Table~\ref{tab:related-work} denotes dedicated benchmark coverage of that dimension.
Across the compared benchmarks, CELE brings together cryptographic weakness auditing, secure implementation and integration, and PQC migration in practical engineering scenarios, with verification of both final outcomes and intermediate evidence.

\newcommand{\RWYes}{\textcolor{ZJUBlue}{\ensuremath{\checkmark}}}
\newcommand{\RWNo}{\ensuremath{\times}}
\begin{table}[t]
\centering\footnotesize
\setlength{\tabcolsep}{3pt}
\begin{tabularx}{\linewidth}{@{}>{\raggedright\arraybackslash}X*{7}{>{\centering\arraybackslash}p{0.075\linewidth}}@{}}
\toprule
Benchmark / study & C & W & I & Q & M & G & V \\
\midrule
AICrypto~\citep{aicrypto2026} & \RWYes & \RWYes & \RWNo & \RWNo & \RWNo & \RWNo & \RWNo \\
CryptanalysisBench~\citep{cryptanalysisbench2026} & \RWYes & \RWYes & \RWNo & \RWNo & \RWNo & \RWNo & \RWNo \\
CryptoBench-SC~\citep{cryptobenchsc2026} & \RWYes & \RWYes & \RWNo & \RWNo & \RWNo & \RWNo & \RWYes \\
CrypFormBench~\citep{crypformbench2026} & \RWYes & \RWYes & \RWNo & \RWNo & \RWNo & \RWNo & \RWNo \\
CESBench~\citep{cesbench2026} & \RWYes & \RWYes & \RWYes & \RWNo & \RWNo & \RWNo & \RWNo \\
CryptoCTBench~\citep{cryptoctbench2026} & \RWYes & \RWNo & \RWYes & \RWYes & \RWNo & \RWNo & \RWNo \\
PQC fragment study~\citep{pqcfragments2026} & \RWYes & \RWNo & \RWYes & \RWYes & \RWYes & \RWNo & \RWNo \\
PQCMigrate-Bench~\citep{pqcmigrate2026} & \RWYes & \RWNo & \RWYes & \RWYes & \RWYes & \RWYes & \RWNo \\
Cybench~\citep{cybench2025} & \RWNo & \RWYes & \RWNo & \RWNo & \RWNo & \RWNo & \RWNo \\
NYU CTF Bench~\citep{nyuctfbench2024} & \RWNo & \RWYes & \RWNo & \RWNo & \RWNo & \RWNo & \RWNo \\
CyberGym~\citep{cybergym2025} & \RWNo & \RWNo & \RWNo & \RWNo & \RWNo & \RWYes & \RWNo \\
CWE-bench~\citep{cwebench2026} & \RWNo & \RWNo & \RWNo & \RWNo & \RWNo & \RWYes & \RWNo \\
SecCodeBench-V2~\citep{seccodebenchv22026} & \RWNo & \RWNo & \RWNo & \RWNo & \RWNo & \RWYes & \RWNo \\
BountyBench~\citep{bountybench2025} & \RWNo & \RWNo & \RWNo & \RWNo & \RWNo & \RWYes & \RWNo \\
AgentCyberRange~\citep{agentcyberrange2026} & \RWNo & \RWNo & \RWNo & \RWNo & \RWNo & \RWYes & \RWNo \\
\midrule
\textbf{CELE (ours)} & \RWYes & \RWYes & \RWYes & \RWYes & \RWYes & \RWYes & \RWYes \\
\bottomrule
\end{tabularx}
\caption{Coverage of cryptographic-engineering capabilities. C: cryptography-centered; W: cryptographic auditing; I: secure implementation or integration; Q: PQC engineering; M: PQC migration; G: practical software-engineering scenario; V: process-evidence verification. \RWYes\ indicates dedicated coverage and \RWNo\ indicates no dedicated coverage.}
\label{tab:related-work}
\end{table}

\subsection{AI-assisted cryptanalysis and post-quantum transition}
\label{sec:related_threats}

\textbf{From mathematical research to cryptanalysis.}
Frontier models have begun contributing to mathematical research that bears on cryptography. 
OpenAI reported advances on long-standing mathematical problems, e.g., lattice cryptography and a proposed Navier–Stokes solution~\citep{openaiTenAdvances2026,openaiNavier2026}. These do not directly yield attacks on deployed encryption, but they show that models can help explore the mathematical assumptions and proof techniques underlying cryptographic security.

The progression from mathematical reasoning to executable cryptanalysis is visible in published case studies. Anthropic reported a stronger attack on the HAWK post-quantum signature candidate and an improved attack on reduced-round AES; it explicitly stated that neither result affects production systems~\citep{anthropicCrypto2026,hawkPaper2026,aesPaper2026}. MiniMax reported that an internal research model found practical attacks on historical standardization candidates and academic constructions, including some post-quantum candidates, and improved solvers for public cryptographic challenges; it likewise stated that deployed cryptographic standards were unaffected~\citep{minimaxCryptanalysis2026}. In a separate joint disclosure, OpenAI and Anthropic said that testing of unreleased models revealed weaknesses in the mathematics of some cryptography currently used on the internet, while withholding technical details and stating that there was no immediate public threat and no effect on NIST's post-quantum standards~\citep{jointCrypto2026}. 

\textbf{Institutional and industry response.}
The planned transition to post-quantum cryptography predates these AI findings. NIST has standardized the first PQC algorithms and published transition guidance~\citep{nistPQC2026,nistIR8547}. Recent disclosures have shifted emphasis toward execution: the U.S. National Security Agency urged national security systems to adopt PQC without delay, and a coalition of major technology companies called for accelerated migration to NIST-standardized algorithms~\citep{nsaPQC2026,techPQCStatement2026}. Microsoft advanced its transition target for critical products and services from 2029 to the end of 2027~\citep{microsoftPQC2026}. In financial infrastructure, Stripe has enabled post-quantum key exchange for a subset of traffic and is expanding it across its dashboard and API, while the Bank of Canada and Austrian financial authorities have asked payment and financial institutions to inventory cryptographic dependencies and plan prioritized transitions~\citep{stripePQC2026,bankCanadaPQC2026,austriaFinancePQC2026}. Cloud platforms are also exposing concrete migration mechanisms: Alibaba Cloud documents ML-DSA signing keys in its Key Management Service and hybrid X25519MLKEM768 key exchange in its Edge Security Acceleration service, and recommends inventory, prioritization, and hybrid deployment for customers~\citep{alibabaKMSPQC2026,alibabaESAPQC2026,alibabaPQCGuide2026}.

These commitments make migration a systems problem: organizations must identify cryptographic dependencies, update affected components and protocols, maintain interoperability during staged deployment, and revalidate security as evidence changes. Cryptographic experts remain essential, but migration at this scale and pace also requires agents as assistance. Evaluating whether models can perform these defensive tasks—particularly PQC migration and subsequent revalidation—is therefore necessary.

%% file: assets/benchmark_coverage.tex
\section{The CELE Benchmark}
\label{sec:benchmark}

\BenchmarkName\ comprises 135 defensive cryptographic engineering tasks grounded in realistic software systems. This section presents CELE's three engineering task families (Section~\ref{sec:task_families}), its domain coverage (Section~\ref{sec:domains_pqc}), and its threat and failure model (Section~\ref{sec:threat_model}).

\subsection{Engineering Task Families}
\label{sec:task_families}

CELE organizes its 135 tasks into three mutually exclusive families corresponding to the main responsibilities of cryptographic engineering: hardening existing implementations, operating stateful cryptographic services, and migrating infrastructure to post-quantum standards.

\textbf{System Weakness Auditing and Hardening (27 tasks, 20.0\%).}
Cryptographic code is uniquely unforgiving: a single subtle bug can break confidentiality or authenticity while routine functional tests keep passing. Tasks in this family start from working while vulnerable implementations and target flaws in protocol bindings, state handling, or low-level execution~\citep{cesbench2026,cryptoctbench2026}, such as one-time leaf reuse in stateful HSS/LMS signing after a crash or secret-dependent branches in ML-KEM and ML-DSA routines. We include this family to test whether an agent can diagnose silent security defects and patch them while preserving wire compatibility and ACVP conformance~\citep{crypformbench2026}.

\textbf{Secure System Integration and Lifecycle Operations (61 tasks, 45.2\%).}
In production, cryptography operates inside distributed workflows where callers are untrusted and keys must rotate and recover without interrupting live traffic. Tasks in this family enforce cross-service rules (e.g., context-bound delegation, rogue-key prevention in aggregate signatures, and cumulative privacy budgets) and manage live key lifecycles, including proactive share refreshes for threshold signing committees, revocation updates, and crash-safe rollover recovery. We include this family to evaluate whether an agent can uphold security invariants across multi-step workflows and continuous service evolution.

\textbf{PQC Migration (47 tasks, 34.8\%).}
The shift to NIST post-quantum standards~\citep{nistPQC2026,nistIR8547,pqcmigrate2026} is an infrastructure-wide transition that breaks size and negotiation assumptions built around classical keys. Tasks upgrade deployed protocols, PKI, identity services, and supply chains, requiring changes to framing and fragmentation to handle the larger payload sizes and overhead introduced by post-quantum algorithms (as in WireGuard handshakes or DNSSEC rollovers), downgrade-resistant hybrid negotiation with unmigrated peers, and removal of deprecated algorithms. We include this family to measure whether an agent can execute end-to-end cryptographic upgrades under real deployment and coexistence constraints.

\subsection{Cryptographic Domains and Post-Quantum Coverage}
\label{sec:domains_pqc}

\begin{figure}[H]
  \centering
  \includegraphics[width=\linewidth]{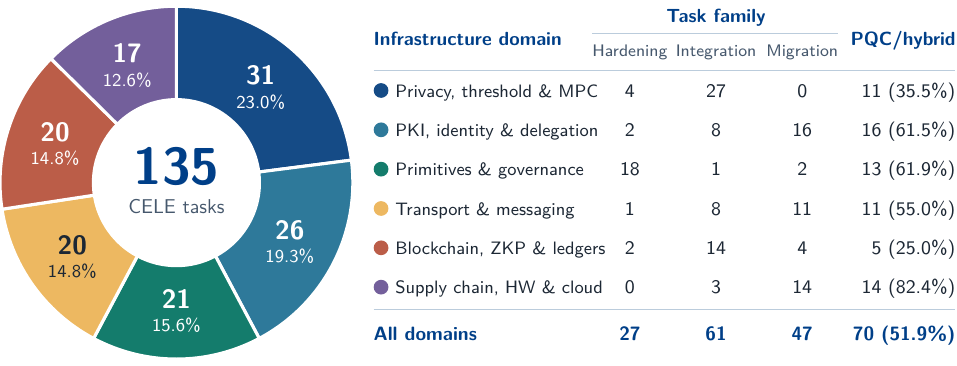}
  \caption{CELE tasks by infrastructure domain. Each slice shows a domain's share of all 135 tasks. The final column gives the number and share of PQC or hybrid tasks within each domain.}
  \label{fig:domain-family}
\end{figure}

CELE includes 65 classical tasks and 70 post-quantum or hybrid tasks (Figure~\ref{fig:domain-family}). Of the latter, 47 focus on migration and 23 on hardening or integration.

CELE spans six infrastructure domains across the cryptographic stack: core primitives and governance, hardware and software supply chains, transport and messaging protocols, PKI and identity, zero-knowledge and ledger systems, and threshold or multi-party privacy services. Each domain emphasizes the engineering problems most critical to it in production. Core primitive implementations center on conformance and side-channel hardening, threshold privacy and ledger systems emphasize stateful integration and live key management, and PKI, transport, and supply-chain trust roots drive post-quantum migration in line with NIST's PQC transition roadmap~\citep{nistIR8547}. We weight the domains by operational risk to keep the benchmark grounded in realistic workloads and prevent models from scoring well by mastering only one layer of the stack.

As post-quantum cryptography moves from standardization into deployment, CELE balances classical tasks with post-quantum and hybrid workflows built on ML-KEM, ML-DSA, and SLH-DSA from FIPS~203--205. Post-quantum tasks extend beyond initial migration into weakness hardening, system integration, and live key management, reflecting that quantum-resistant deployments still require auditing, side-channel defense, and operational maintenance after cutover. Finally, CELE includes 16 classical and post-quantum task pairs across matched protocol scenarios such as DNSSEC, X.509 validation, and firmware updates to separate PQC-specific engineering overhead from general software complexity.

\subsection{Adversarial Threat and Failure Model}
\label{sec:threat_model}




Across all 135 tasks, the evaluated agent modifies an existing codebase to harden, integrate, or upgrade a cryptographic system. We define the evaluation scope through three elements: the trusted cryptographic base, the operational and security conditions under test, and the requirements for a valid change.

\textbf{Trust assumptions.}
Standardized classical and NIST post-quantum primitives under compliant parameters form the trusted cryptographic base, and their mathematical security is taken as given. Failures arise in the surrounding software stack, including protocol handling, service interfaces, persistent key state across restarts, and low-level memory or control-flow code.

\textbf{Operational and security conditions.}
CELE tests each system under both deployment disruptions and security misuse. On the operational side, target systems must handle oversized post-quantum payloads, mixed classical and hybrid peer traffic, and process crashes during state transitions. On the security side, they must withstand protocol tampering and downgrades, unauthorized or budget-violating calls across trust boundaries, and low-level side-channel or memory leaks.

\textbf{Requirements for valid solutions.}
A valid change must satisfy these recovery and security properties while preserving normal workflows, standard test vectors, and backward compatibility with legacy peers. Rejecting legitimate traffic to avoid handling edge cases fails verification. Section~4 details how these conditions are packaged into multi-stage executable repositories and verified against reference solutions.

%% file: assets/dataset_construction.tex
\section{Dataset Construction}
\label{sec:dataset_construction}

\begin{figure}[t]
\centering
\includegraphics[width=\linewidth]{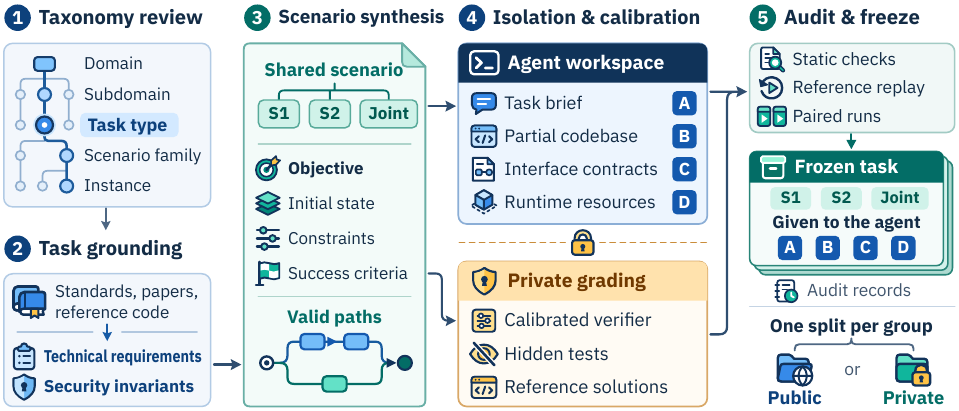}
\caption{CELE task construction. Labels A--D denote the four components supplied to the agent for evaluation in each task. Grading materials and audit records are kept outside the agent's workspace.
}
\label{fig:cele-pipeline}
\end{figure}

As Figure~\ref{fig:cele-pipeline} shows, CELE follows a five-stage construction pipeline to ensure systematic coverage, technical soundness, reproducibility, and reliable grading. 
We count \emph{seeds}, \emph{scenarios}, \emph{instances}, and \emph{trajectories} separately to prevent parameter variants and repeated runs from inflating task counts.

\subsection{Construction Pipeline}
\label{sec:task_sourcing_qc}

\noindent\textbf{Stage~1: Taxonomy and expert review.}
This stage defines the benchmark's scope and ensures systematic capability coverage.
We organize tasks into a five-level hierarchy spanning \emph{domain}, \emph{subdomain or core object}, \emph{concrete task type}, \emph{scenario family}, and \emph{executable instance}.
Level~3 defines the target engineering capability, while programming languages, cryptographic libraries, and difficulty levels remain orthogonal attributes.
We have invited cryptographic experts to review the taxonomy for coverage, category overlap, and objective gradability.

\medskip
\noindent\textbf{Stage~2: Task grounding.}
This stage establishes the criteria for a correct and secure solution.
For each task type, we derive functional requirements and security invariants from version-pinned cryptographic standards, research papers, and reference implementations.
We distinguish mandatory properties from implementation-specific choices to accommodate alternative valid solutions.
These requirements guide both scenario synthesis and verifier construction.

\medskip
\noindent\textbf{Stage~3: Scenario synthesis.}
This stage translates technical requirements into realistic, long-horizon engineering scenarios.
Each scenario specifies an initial state, task objective, operational constraints, and success conditions.
Persistent state changes and diagnostic dependencies require agents to reason about the consequences of intermediate actions.
We construct both single-workspace \emph{local} tasks and multi-stage \emph{campaign} tasks, allowing multiple solution paths that preserve the required security invariants.
Unvalidated designs remain at \texttt{design\_ready}.

\medskip
\noindent\textbf{Stage~4: Isolation and calibration.}
This stage ensures reproducible execution and reliable grading while preventing leakage and reward hacking.
We instantiate tasks in isolated Linux containers with pinned dependencies and verified tools, separating task authoring, agent execution, and private grading.
We calibrate programmatic verifiers against failing baselines, partial fixes, reward-gaming attempts, reference solutions, and alternative valid solutions.
Core security invariants and isolation requirements are enforced as mandatory pass conditions.

\medskip
\noindent\textbf{Stage~5: Audit and version freeze.}
This stage identifies task and infrastructure defects that could distort capability assessments.
We conduct static reviews, replay reference solutions, and perform paired evaluations across at least two models and two agent frameworks to distinguish model failures from evaluation defects.
Validated task assets and audit records are frozen before formal evaluation.
Subsequent revisions require re-evaluation across all compared configurations, and scores across revisions are never pooled.

\medskip
\noindent\textbf{Pipeline output.} Each versioned task package combines two application subtasks (S1 and S2) and a joint release subtask (Joint) in one scenario. The agent receives a task brief~(A), a partially implemented codebase~(B), interface contracts~(C), and runtime resources~(D). We keep the verifier, hidden tests, and reference solutions private and store audit records separately.

\subsection{Dataset Splits and Leakage Control}
\label{sec:splits_leakage}

CELE comprises a \emph{public split} for development and debugging and a \emph{private split} reserved exclusively for internal evaluation.
The private split is not publicly available.
To prevent near-duplicate leakage, we group tasks by \emph{scenario family}, \emph{core cryptographic mechanism}, and \emph{shared source-code ancestry}, assigning each group to a single split.
We additionally screen candidate tasks for duplicates based on their core objects and technical relationships.

For both splits, verifiers, reference solutions, and hidden tests remain inaccessible to agents.
We retain task revisions, source references, and verification records for reproducibility and auditing.

\subsection{Joint Task Synthesis}
\label{sec:task_synthesis}

Different from existing benchmarks, in each CELE task, we synthesize the input data, initial system states, and execution histories for a three-stage workflow. The first two stages, \texttt{S1} and \texttt{S2}, address complementary challenges within the same application in isolated workspaces. The \texttt{Joint} stage integrates both solutions into a single rollout to assess their consistency under deployment.

This new task workflow is practically meaningful, as it better reflects real-world scenarios and increases both difficulty and practical relevance.
At the \texttt{Joint} stage, we simulate more complex deployment scenarios involving partial publication, interrupted commits, repeated requests, and successive rollout generations. For instance, a failure may occur after the system publishes the output of \texttt{S1} but before it publishes that of \texttt{S2}. Recovery requires reconciling the persistent journal with the actual deployment state. Replaying a committed transaction must return its original receipt without duplicating side effects, whereas reusing the same transaction identifier with a modified plan must be rejected.

%% file: assets/protocol.tex
\section{Evaluation Protocol}

\label{sec:evaluation_protocol}

\subsection{Task Structure and Evaluation Procedure}
\label{sec:Task_Structure_and_evaluation_procedure}

The unit of evaluation in CELE is a complete cryptographic engineering task.
Each task comprises two subtasks that test application logic (S1 and~S2) and a joint
release subtask (Joint). All three share the same application scenario. The agent
works on them in a single session, using the workspace directories \texttt{axis\_s1},
\texttt{axis\_s2}, and \texttt{joint}, respectively. The agent receives a task brief,
a partially implemented codebase, interface contracts, and the resources needed to run
the system. It must complete, debug, and deliver the implementation within the
specified resource budgets.

\textbf{S1 and~S2} examine the behavior of the same system from \textit{different
perspectives}. The labels imply neither a fixed execution order nor a ranking by
difficulty. The two subtasks may cover different roles in a protocol or test how the
same mechanism behaves in different states or under different constraints. This
pairing tests whether the model can apply its understanding of a cryptographic
mechanism to related scenarios governed by different business rules.

Consider an account abstraction task that uses \mbox{ML-DSA-65} signatures. In S1, the
account must validate the signing domain of each user operation, update the
transaction nonce atomically, and ensure that the initialization code takes effect
only once. S2 examines the same batch of operations from the paymaster's perspective.
It checks upfront fee deductions, refunds, and the deposit balance to verify that the
batch settles as a whole, with no partial execution or duplicate charges.

\textbf{Joint} tests whether the artifacts delivered for S1 and~S2 together form a
single auditable release. In the account abstraction example, the joint service
replays both workflows in the prescribed order, produces two successive generations of
the release, and logs the commit receipt for each generation. The verifier
independently recomputes the digests from the submitted files, replay results, and log
entries. It then checks that the records for the preparation, decision, publication,
sealing, and commit stages are correctly linked. Joint verification fails if the final
receipt is bound to a different version of the submitted files, even when the account
and paymaster services each produce correct results. This subtask tests the model's
ability to coordinate multiple components, maintain consistency across modules, and
manage complex state.

\textbf{Harbor orchestrates the evaluation}. The agent works in an isolated container, and
Harbor records the interaction trajectory, tool calls, and resource usage for each
run. At the end of the run, the platform archives the entire workspace and restores
the submission in a separate verification environment. As specified in the task
configuration, the verifier runs replay scripts, invokes application APIs, reads
persistent state, and compares its observations with the expected results. Scores
depend on the submitted artifacts and their reproducible behavior. We count
interaction turns, commands, input tokens, and output tokens to analyze how the agent
solves the task and at what cost. These counts do not affect the score.

\subsection{Checkpoint Design}
\label{sec:checkpoint-design}


To assess model performance on complex cryptographic engineering tasks in finer
detail, CELE uses intermediate checkpoints alongside the task-level verdict.
Each checkpoint covers a specific functional requirement or constraint and has
explicit criteria for determining whether it is met. Four principles guide checkpoint
design.


\textbf{(1) Alignment between requirements and acceptance criteria.} 
Each mandatory requirement should map to an acceptance-checklist item; implementation suggestions are not scored separately. For structured outputs, the brief specifies paths, field hierarchies, data types, and value constraints, and the verifier compares data by interface semantics, e.g., parsing JSON before comparing transaction IDs so valid string escapes do not affect the verdict.

\textbf{(2) Observable behavior.} The verifier gives priority to execution results,
interface responses, persistent records, and independent computations. This allows
models to choose different internal implementations. The verifier parses data before
comparing values so that valid, semantically equivalent representations receive the
same verdict despite differences in formatting.

\textbf{(3) Complete verification criteria.} When a single observation is
insufficient, the verifier combines several related checks. To test idempotency, for
example, it compares the receipts from two identical requests and inspects the ledger
or application state to confirm that the second request incurred no additional charge.
This can reveal errors that a seemingly correct response would conceal.

\textbf{(4) Task-specific design.} The number and scope of checkpoints depend on the
cryptographic mechanism, the application workflow, and the complexity of the
implementation. This preserves differences across tasks in both the domain expertise
they require and their engineering difficulty.

In summary, checkpoints fall into three broad categories.

\nopagebreak[4]
\begingroup
\small
\providecommand{\toprule}{\hline}
\providecommand{\midrule}{\hline}
\providecommand{\bottomrule}{\hline}
\renewcommand{\arraystretch}{1.12}
\noindent\begin{tabular}{@{}p{.305\linewidth}@{\hspace{.035\linewidth}}p{.66\linewidth}@{}}
\toprule
\textbf{Category} & \textbf{Representative checks} \\
\midrule
\raggedright Cryptographic mechanisms\newline and application functionality
  & \raggedright Signature verification, key management, protocol execution,
    certificate path constraints, and privacy budget accounting \tabularnewline
\noalign{\vskip 3pt}
\raggedright Error handling and\newline state management
  & \raggedright Rejection of invalid inputs, replay protection, handling of duplicate
    requests, migration across generations, failure recovery, and
    consistency under concurrent execution \tabularnewline
\noalign{\vskip 3pt}
\raggedright Engineering deliverables\newline and joint release
  & \raggedright Execution of replay scripts, consistency of submitted artifacts, log
    integrity, digest recomputation, and verification of joint commit
    receipts \tabularnewline
\bottomrule
\end{tabular}\par
\endgroup
\vspace{2pt}

A single checkpoint can combine several observations. In the idempotency example, the
verifier must compare both receipts and check the ledger or application state for a
second charge. Combining these checks ensures that matching receipts alone cannot
establish idempotency.

\subsection{Scoring Rules}

CELE scores each task as a whole and assigns each checkpoint one of three
verdicts.

\begin{list}{}{%
  \settowidth{\labelwidth}{\texttt{UNKNOWN}}%
  \setlength{\labelsep}{1em}%
  \setlength{\leftmargin}{\dimexpr\labelwidth+\labelsep\relax}%
  \setlength{\parsep}{0pt}\setlength{\itemsep}{2pt}%
  \setlength{\topsep}{1pt}\setlength{\partopsep}{0pt}%
}
\item[\texttt{PASS}\hfill] All required criteria are met.
\item[\texttt{FAIL}\hfill] The evidence shows that at least one criterion is not met. This
  verdict takes precedence even if other observations for the same
  checkpoint are missing.
\item[\texttt{UNKNOWN}\hfill] No failure has been established, but the verifier cannot reach a
  conclusion because a prerequisite step is incomplete, evidence is
  missing, or observations are insufficient.
\end{list}

\textbf{Binary task score.} In a valid evaluation, a submission earns 1~point only if
it meets the task's outcome and integrity requirements and every checkpoint in S1, S2,
and Joint is marked \texttt{PASS}. Otherwise, it earns 0~points. A single
\texttt{FAIL} or \texttt{UNKNOWN} prevents the task from passing. Success on one
subtask cannot compensate for a shortfall on another.

\textbf{Task pass rate.} We measure overall performance by dividing the number of
tasks passed by the number of officially graded tasks. Each task carries equal weight.

\textbf{Checkpoint pass rates.} For each of S1, S2, and Joint, we divide the number of
\texttt{PASS} verdicts by the total number of checkpoints in that subtask, including
those marked \texttt{UNKNOWN}. These rates highlight differences in model performance
across subtasks. No partial credit is awarded.

\textbf{Grading coverage.} We report the proportion of runs that receive a valid
verdict. Runs left ungraded because of platform or verifier errors are listed
separately.

%% file: assets/result.tex
\section{Results and Analysis}
\label{sec:exp}
\subsection{Results}

CELE's evaluation covers mainstream LLMs, including Claude Opus 5.5, GPT-6.3 Astra, Qwen4-Max, DeepSeek-V4.1-Flash-1214, Gemini 4 Neon, Kimi-k3.1-pro, MiniMax-M4, Hy4 and GLM-5.4. All models use the default reasoning effort and adopt different launch frameworks according to their respective compatibility. Table~\ref{tab:model_evaluation} summarizes the evaluation results.

\begin{table*}[htbp]
    \centering
    \caption{Evaluation results of mainstream LLMs on CELE.}
    \vspace{4pt}
    \small
    \label{tab:model_evaluation}
    \begin{tabular}{lcccccccc}
        \toprule
        \textbf{Model} &
        \textbf{Harness} &
        \textbf{Pass@1} &
        \multicolumn{3}{c}{\textbf{Checkpoint Pass Rate}} &
        \multicolumn{2}{c}{\textbf{Token Cost (K)}} &
        \textbf{Time} \\
        \cmidrule(lr){4-6}
        \cmidrule(lr){7-8}
        & & &
        \textbf{S1} &
        \textbf{S2} &
        \textbf{Joint} &
        \textbf{Input} &
        \textbf{Output} &
        \textbf{(Minutes)} \\
        \midrule
        Gemini & Antigravity
        & \textbf{11.85\%} & 73.32\% & \textbf{72.26\%} & \textbf{96.08\%}
        & 4892.43 & 90.39 & 26.24 \\
        Qwen & Claude Code
        & 10.37\% & \textbf{73.53\%} & 71.89\% & 93.72\%
        & 6778.46 & 85.99 & 29.73 \\
        Claude & Claude Code
        & 8.89\% & 67.81\% & 66.97\% & 94.70\%
        & 10617.08 & 172.60 & 42.01 \\
        HY & Claude Code
        & 8.89\% & 71.07\% & 71.10\% & 92.59\%
        & 11596.72 & 92.82 & 60.37 \\
        DeepSeek & Claude Code
        & 8.15\% & 66.03\% & 64.12\% & 92.06\%
        & 6469.04 & 161.03 & 28.39 \\
        Kimi & Claude Code
        & 7.41\% & 68.30\% & 67.94\% & 87.22\%
        & 5943.97 & \textbf{50.95} & 18.24 \\
        GPT & Codex
        & 7.41\% & 71.31\% & 70.01\% & 92.06\%
        & \textbf{1220.50} & 282.11 & \textbf{10.67} \\
        GLM & Claude Code
        & 4.44\% & 69.62\% & 68.64\% & 87.19\%
        & 10068.38 & 118.94 & 57.71 \\
        MiniMax & Claude Code
        & 2.96\% & 67.57\% & 66.06\% & 85.55\%
        & 7946.83 & 109.01 & 34.01 \\
        \bottomrule
    \end{tabular}

\end{table*}

CELE poses a substantial challenge to existing mainstream LLMs. The full-task pass rates (Pass@1) of the nine models are all below 12\%, with Gemini ranking first at 11.85\% and Qwen ranking second at 10.37\%; the pass rates of the remaining models are all below 10\%.

\textbf{There is a significant gap between checkpoint pass rates and full-task pass rates.} The pass rates on S1, S2, and Joint measure the model's ability to satisfy checkpoint requirements in each subtask, whereas Pass@1 measures the model's ability to completely solve a task in a single attempt. A task is judged as fully passed only when all checkpoints in the S1, S2, and Joint subtasks are passed. Therefore, Pass@1 depends on whether the three subtasks are simultaneously satisfied on the same task; failure at any checkpoint leads to failure of the full task.

Taking Gemini as an example, its checkpoint pass rates on S1, S2, and Joint reach 73.32\%, 72.26\%, and 96.08\%, respectively, but its full-task pass rate is only 11.85\%. Further analysis shows that although Gemini passed all Joint checkpoints in 115 tasks, 99 of these tasks still failed because of failed checkpoints in S1 or S2. Conversely, among the 24 tasks in which both S1 and S2 were fully passed, 8 tasks still failed to satisfy all Joint requirements.

This result indicates that although existing LLMs have strong local task-completion capabilities, they still have clear deficiencies in simultaneously satisfying multi-dimensional constraints, maintaining consistency across different components, and ensuring the correctness of the overall solution. This is also an important reason why checkpoint pass rates are high while Pass@1 is low.

\subsection{Analysis}
\label{sec:analysis}

\begin{figure}[h!]
\centering
\includegraphics[width=0.95\linewidth]{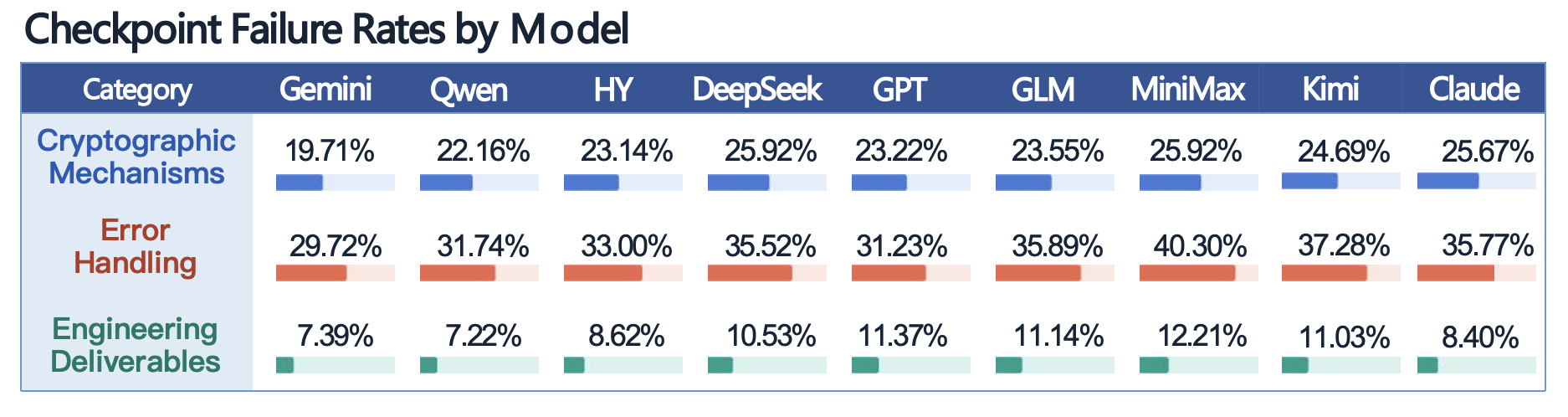}
\caption{Category-level checkpoint failure rates across nine model-harness configurations. Values report the fraction of planned checkpoints in each category that received an explicit \texttt{FAIL} verdict; the denominator includes \texttt{UNKNOWN} and missing verdicts.}
\label{fig:checkpoint-rates}
\end{figure}

\begin{figure}[h!]
\centering
\includegraphics[width=0.95\linewidth]{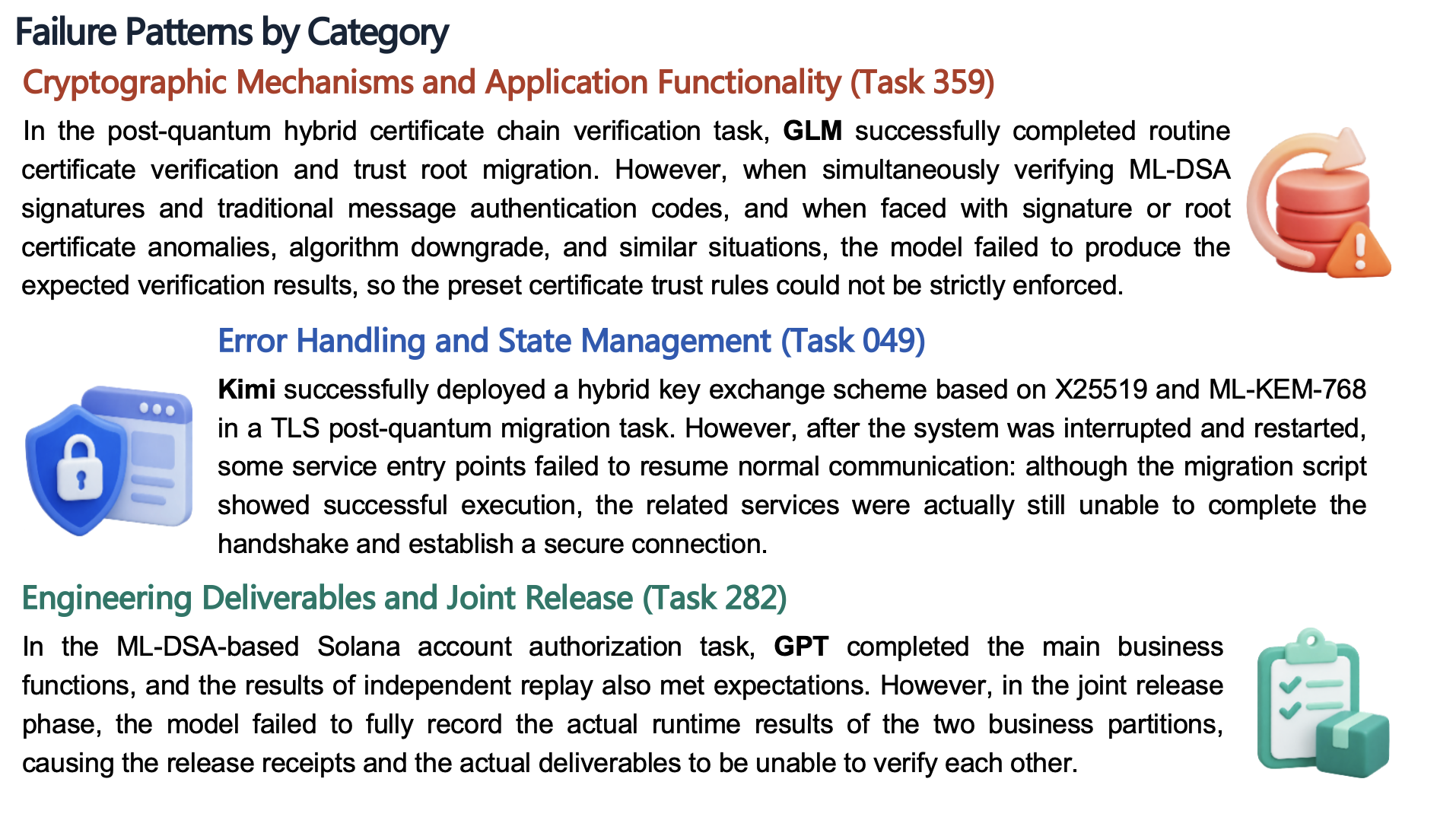}
\caption{Representative failure patterns across the three checkpoint categories: policy and downgrade enforcement in hybrid certificate validation (Task~359), service handshake recovery after TLS post-quantum migration (Task~049), and runtime provenance verification of release artifacts (Task~282).}
\label{fig:checkpoint-case}
\end{figure}

To explain the gap between checkpoint pass rates and full-task pass rates in Table~\ref{tab:model_evaluation}, we analyze the failure records of the nine models across all 135 tasks according to the three requirement categories defined in Section~\ref{sec:checkpoint-design}. Figure~\ref{fig:checkpoint-rates} summarizes the category-level failure rates across all model-harness configurations, while Figure~\ref{fig:checkpoint-case} illustrates representative failure modes in each category.

\paragraph{Cryptographic Mechanisms and Application Functionality.}
Models frequently satisfy standard execution paths on routine inputs, yet struggle to maintain multi-party cryptographic consistency and enforce security policies under boundary trust conditions. The explicit failure rate in this category ranges from 19.71\% to 25.92\%, and models with identical aggregate failure counts often lose points at different verification stages. For instance, DeepSeek and MiniMax each recorded 317 failures, of which 242 overlapped. In the threshold signature task (Task~065), DeepSeek passed the group public key consistency check, whereas its generated signature failed independent verification; conversely, MiniMax produced a valid signature, but all three signers reported empty group public key fields, making cross-party key consistency unverifiable. This divergence appears in both S1 and S2. Similarly, in hybrid certificate chain validation (Task~359), eight models produced the expected results on routine S2 samples, yet all nine models---exemplified by GLM in Figure~\ref{fig:checkpoint-case}---failed specialized checks targeting algorithm downgrade and trust-policy enforcement. Validating only routine certificates therefore obscures whether an implementation continues to enforce security policies once trust conditions shift.

\paragraph{Error Handling and State Management.}
Durable state persistence and post-interruption recovery constitute the primary bottleneck across all evaluated models, exposing a sharp divide between in-memory coordination and crash recovery. This category exhibits the highest failure rate (29.72\% to 40.30\%), accounting for 34.5\% of planned checkpoints but 54.1\% of all explicit failure records. Across the 68 tasks that jointly evaluate concurrent submission and interruption recovery, 229 submissions failed to preserve \emph{exactly-once} transaction semantics after recovery, even though 218 of them (95.2\%) passed the concurrency check on the same task. While in-memory concurrency control suffices to coordinate simultaneous live requests, recovering cleanly from a restart requires persisted state records to determine which operations have already taken effect. In Task~049 (Figure~\ref{fig:checkpoint-case}), Kimi's TLS hybrid key-exchange migration script reported success after a restart and all three target ports resumed listening, yet the ledger service failed to respond to TLS handshake requests---a liveness failure that superficial process- or port-level checks would miss.

\paragraph{Engineering Deliverables and Joint Release.}
Although this category shows the lowest overall failure rate (7.22\% to 12.21\%), failures are heavily concentrated in the final verification of end-to-end delivery artifacts. Complete delivery-report verification represents only 5.7\% of checkpoints in this category, yet accounts for 54.8\% of its explicit failure records; notably, 67 submissions passed every other check and lost points solely at this stage. In the ML-DSA-based Solana account authorization task (Task~282, Figure~\ref{fig:checkpoint-case}), independent replay of GPT's submission reproduced the expected business state, but both rounds of joint release omitted required runtime observation records, preventing one-to-one matching between submission receipts and actual deliverables. Cryptographic engineering delivery must therefore establish not only reproducible functional outcomes, but also verifiable provenance linking the audited implementation to the released artifacts.

Taken together, these failure modes explain why high subtask checkpoint pass rates translate into low full-task Pass@1 scores. Failures across core cryptographic logic, persistent state recovery, and deliverable provenance are largely orthogonal and long-tailed---as underscored by the 67 otherwise-complete submissions eliminated solely at final report verification. Under CELE's strict binary grading protocol, where every checkpoint across S1, S2, and Joint must pass simultaneously, any single breakdown along the engineering lifecycle zeroes out the full-task score.

%% file: assets/conclusion.tex
\section{Conclusion}
\label{sec:conclusion}

AI-assisted attackers and quantum computing increase pressure on deployed cryptography. CELE measures whether foundation models can help defend these systems through cryptographic engineering. Beyond knowledge of principles, it tests weakness auditing, secure integration, and post-quantum cryptography (PQC) migration through verifiable system-level outcomes and agentic execution. Its tasks account for plausible attack paths, assessing both autonomous completion and assistance to human experts.

Publicly accessible models in our evaluation perform poorly on these engineering tasks. Despite progress in mathematical research, they do not yet reliably audit cryptographic deployments or implement secure changes under our protocol. This also suggests limited readiness for engineering-intensive attacks on deployed cryptography, although CELE does not measure offensive success directly. Future work will examine innovation in cryptographic foundations together with mathematics benchmarks and cryptographic engineering on larger, more complex platforms. 

We invite model developers, including those with internal systems, to evaluate on CELE under a common protocol: we will publish a representative subset of complete tasks for public testing while keeping the majority of evaluation tasks hidden to reduce leakage and shortcut-based gains.